\documentclass[%
 reprint,
superscriptaddress,
 amsmath,amssymb,
 aps,
pra,
]{revtex4-2}

\usepackage[T1]{fontenc}

\usepackage{graphicx}
\usepackage{dcolumn}
\usepackage{bm}
\usepackage{hyperref}

\usepackage{multirow}
\usepackage{braket}

\newcommand{\dif}{\mathrm{d}}

\begin{document}

\preprint{}

\title{Impurities in squeezed heteronuclear K-Rb quantum droplets}

\author{Ivan Poparić}
\affiliation{%
  Faculty of Science, University of Split, Ruđera Boškovića 33, HR-21000 Split, Croatia}%
\affiliation{
  Departament de Física, Universitat Politècnica de Catalunya, Campus Nord B4-B5, E-08034 Barcelona, Spain
}%
\affiliation{Faculty of Science, University of Zagreb, Zagreb, Croatia}

\author{Petar Stipanović}%
\affiliation{%
  Faculty of Science, University of Split, Ruđera Boškovića 33, HR-21000 Split, Croatia}%


\author{Jordi Boronat}
\affiliation{
  Departament de Física, Universitat Politècnica de Catalunya, Campus Nord B4-B5, E-08034 Barcelona, Spain
}%

\author{Leandra Vranješ Markić}%
\affiliation{%
  Faculty of Science, University of Split, Ruđera Boškovića 33, HR-21000 Split, 
Croatia}%



\date{\today}

\begin{abstract}
Using quantum Monte Carlo and density functional theory, we  
investigate the effects of a single impurity on quantum liquid droplets formed by a mixture of ${}^{41}$K and ${}^{87}$Rb atoms. Motivated by the experimental realizations of quantum droplets, we consider squeezed droplets which are confined along one spatial direction. 
We add as impurity a ${}^{41}$K atom in a 
different hyperfine state from that of the potassium atoms forming the droplet and investigate the energetic and structural properties of 
the resulting droplets. Particularly, we explore the dependence of the impurity binding energy on both the Rb-impurity interaction strength and the confinement strength. We find that stronger confinement substantially enhances the impurity binding energy. For relatively small droplets and confinement strength at which both methods are applicable, the results obtained with the two approaches are generally in good agreement.  Our results further reveal that adding a single impurity in squeezed droplets substantially reduces the critical atom number for binding, allowing droplets containing only tens of atoms to remain bound.
\end{abstract}

\maketitle

\section{\label{sec:I}Introduction}

Formation and stability of ultradilute Bose-Bose liquid droplets 
was predicted
by Petrov in 2015~\cite{petrov_quantum_2015}, and a few years later their 
existence was confirmed in experiments with hyperfine $^{39}$K mixtures and 
later on with $^{39}$K-$^{87}$Rb, $^{41}$K-$^{87}$Rb and $^{23}$Na-$^{87}$Rb 
mixtures~\cite{cabrera_quantum_2018, semeghini_self-bound_2018, 
derrico_observation_2019, Cavicchioli_2025, Guo_2021}. These droplets are stable 
due to quantum fluctuations and thus cannot be described with a 
mean-field (MF) approximation. Their theoretical description requires 
corrections to MF, which at first order are given by  
the Lee-Huang-Yang (LHY) term.
Ultradilute droplets have densities that are orders of magnitude lower than 
those of liquid $^4$He and, unlike $^4$He droplets, they require a critical (minimum) 
number of atoms to achieve self-binding. The lowest number of atoms 
achieved in experiments with confined droplets in Tarruell's group was around 
3500 \cite{cabrera_quantum_2018}, which is about an order of magnitude lower 
than in the spherical droplets produced in the Florence 
experiment~\cite{ semeghini_self-bound_2018}. When the droplet is confined 
towards a two-dimensional (2D) state, that critical atom number 
reduces~\cite{sanuy_squeezing_2024,vranjesmarkic_2026}, and it is expected to 
reach the limit $N=2$ in the case of a pure two-dimensional 
system~\cite{Astrakharchik}.

The existence of unconfined three-component droplets with a shell structure has 
recently been predicted~\cite{Ma_Cui_2025}. Although they do not represent the 
ground-state of the system~\cite{Ancilotto_comment}, it has been argued that it 
would be possible to realise them experimentally~\cite{Ma_Cui_reply}. Subsequent 
research, using the wetting route to engineer suitable 
properties~\cite{Ancilotto_2026}, has found a regime for which three-component 
mixtures form ground-state shell shape droplets and, furthermore, has shown the 
stability of a vortex in them.
 For other mixtures, a more favorable 
configuration is a chain of droplets with a supersolid 
structure~\cite{Ancilotto_2025}. The enlarged parameter space offered by the 
third component, which introduces additional mass and interactions, leads 
to the possibility of new phases that have not yet been sufficiently explored. 
In fact, studies of three-component mixtures in one dimension have shown 
distinct droplet regimes, including those where the minority component  can be 
untrapped, partially trapped, or fully confined by the majority-component 
droplet, depending on the interspecies coupling and population 
imbalance~\cite{Englezos_2025,Englezos_2026}. On the other hand, in two 
dimensions the study of a bosonic quantum droplet with a third minority 
fermionic component, revealed modifications of the droplet density and 
effective droplet-mediated interactions between fermionic 
atoms~\cite{Pelayo_2024}.

Reducing the third component to a single particle leads the problem to the 
treatment 
of an impurity. The study of impurities in quantum systems started in solid 
state physics with considerations of an electron interacting with phonons of an 
ion lattice~\cite{landau1948effective}. Landau named the resulting 
quasiparticles polarons, which in that case, due to the bosonic nature of 
lattice phonons, were Bose polarons. The polaron problem has been extensively 
studied in cold atoms as well, providing insight into many-body physics 
in complex environments~\cite{Grusdt_2025,Massignan_2026}.

The physics of the Bose polaron becomes richer when the host itself is 
multicomponent. 
Impurities immersed in two-component Bose-Einstein condensates have been shown 
to exhibit tunable mediated 
interactions~\cite{compagno2017tunable,keiler_polarons_2021}, give rise to 
magnetic polarons through coupling to spin-wave excitations~\cite{Ashida2018}, 
and induce miscible–immiscible transitions in the host 
medium~\cite{Boudjemaa_2020}. Further intriguing phenomena emerge when 
impurities are coupled to self-bound quantum droplets. In this context, 
one-dimensional studies have shown that the droplet can provide an effective 
trapping potential for the impurity~\cite{Abdullaev_2020}, while the impurity, 
in turn, can significantly modify the density and correlation properties of the 
droplet~\cite{diplaris_phases_2026}.

Bighin \textit{et al.}~\cite{bighin_impurity_2022} carried out the first 
comprehensive 
exploration of the problem of a mobile impurity in three-dimensional (3D) 
liquid quantum droplets, providing a detailed description of a potassium 
impurity in a ${}^{41}$K-${}^{87}$Rb mixture. Depending on the interactions, it 
was found that the impurity could reside either in the centre or at the surface 
of the self-bound droplet. The studied droplets had several times larger numbers 
of particles than the critical values and, in most 
of the presented results, the droplets exhibited a flat central density 
profile, characteristic of saturated droplets. 

The effect of impurities in droplets that are close to self-binding threshold has not been explored so far. In order to study these effects, in the present work  we focus 
on quasi-2D ${}^{41}$K-${}^{87}$Rb droplets with a $^{41}$K atom in an another 
hyperfine state that acts as impurity. Analogously to $^{39}$K droplets 
\cite{sanuy_squeezing_2024,vranjesmarkic_2026}, we expect bound droplets with 
much smaller particle numbers due to confinement. This allows us to study the 
droplets  with both density functional theory (DFT) and quantum Monte Carlo (QMC)
simulations, with the additional benefit of testing the quality of density 
functional approaches for small particle numbers. 

In Section II, we define the system and introduce the density functional used 
for the analysis, while in Section III we describe the quantum Monte Carlo 
method. The results are presented in Section IV, and Section V gives the summary 
of results and main conclusions.

\section{\label{sec:M}Mean-field and Lee-Huang-Yang density functional}

The systems that we study are
binary ${}^{41}$K-${}^{87}$Rb mixtures confined along 
the $z$-axis. 
The droplet mixture contains both boson species in the hyperfine ground state 
$\ket{F=1,m_F=1}$. It is worth noticing that the properties of these droplets 
have been extensively 
studied in 3D ~\cite{derrico_observation_2019,Cikojevic_KRb,bighin_impurity_2022}. 
Particularly, it was shown in Ref.~\cite{Cikojevic_KRb} that the density 
profiles obtained with the MF+LHY functional do not differ significantly from 
the results obtained using quantum Monte Carlo functionals which are universal 
with respect to scattering length and effective range. Therefore, in this work 
we use the MF+LHY energy functional, 
\begin{equation}\label{eq:enfunc}
    \begin{aligned}
        E = \sum_i&\int \dif\vec{r}\,\left[\frac{\hbar^2}{2m_i}|\nabla\psi_i(\vec{r})|^2 + \frac{1}{2}m_i \omega_{i,z}^2 z^2 \rho_i(\vec{r})\right] + \\ 
        \frac{1}{2}\sum_{i,j}g_{ij}&\int \dif\vec{r}\, \rho_i(\vec{r})\rho_j(\vec{r})
        + \int \dif\vec{r}\,\mathcal{E}_{\text{LHY}}[\rho_i(\vec{r}),\rho_j(\vec{r})],
    \end{aligned}
\end{equation}
where $\rho_i(\vec{r}) = |\psi_i(\vec{r})|^2$ is the number density of component 
$i$ and $m_i$ is the mass. We label ${}^{41}$K atoms  with the index $i=1$ and 
${}^{87}$Rb atoms with the index $i=2$. The interaction coupling constants are 
given by 
$$
g_{ii} = \frac{4\pi\hbar^2 a_{ii}}{m_i}, \quad g_{12} = g_{21} = \frac{2\pi\hbar^2 a_{12}}{m_r},
$$
with $m_r$ being the reduced mass, and $a_{ij}$ the $s$-wave scattering lengths. 
Confinement 
in the $z$-direction is realized by adding an external harmonic potential with 
frequency $\omega_{i,z} = \frac{\hbar}{m_i a_z^2},$ where $a_z$ is the harmonic 
oscillator length. The oscillator length that we use is $a_z = f \times 
0.639\,\mu\text{m}$, where $f$ is a squeezing factor. The baseline oscillator 
length ($0.639\,\mu\text{m}$) is taken from the experiment done with 
potassium droplets~\cite{cabrera_quantum_2018}. 
The same potential was previously used in our studies of potassium 
droplets~\cite{sanuy_squeezing_2024,poparic2025}.

The Lee-Huang-Yang (LHY) energy density is given as~\cite{petrov_quantum_2015}
\begin{equation} \label{eq:LHY-mix}
    \begin{aligned}
        &\mathcal{E}_{\text{LHY}}[\rho_1,\rho_2] = \\ 
        &\quad\frac{8}{15\pi^2}\left(\frac{m_1}{\hbar^2}\right)^{\frac{3}{2}}(g_{11}\rho_1)^{\frac{5}{2}}
        f\left(\frac{m_2}{m_1}, \frac{g_{12}^2}{g_{11}g_{22}}, \frac{g_{22}\rho_2}{g_{11}\rho_1}\right),
    \end{aligned}
\end{equation}
where, for the case of mean-field collapse, $g_{12}^2 = g_{11}g_{22}$, the function $f(z, 1, x)$ may be expressed as~\cite{minardi2019}
\begin{equation}
    f(z,1,x) \simeq (1+z^{\frac{3}{5}}x)^{\frac{5}{2}}.
\end{equation}
Applying the variational principle to the energy functional~\eqref{eq:enfunc} results in a coupled pair of generalized Gross-Pitaevskii equations (GPEs)
\begin{equation} \label{eq:eGPE}
    \begin{aligned}
        &i\hbar\frac{\partial\psi_i(\vec{r},t)}{\partial t} 
        = \mathcal{H}_i\psi_i (\vec{r},t)
        = \bigg[\frac{-\hbar^2}{2m_i}\nabla^2 
        + \frac{1}{2}m_i \omega_{i,z}^2 z^2\\
        &+ g_{ii}|\psi_i(\vec{r},t)|^2
        + g_{ij}|\psi_j(\vec{r},t)|^2
        + \frac{\partial \mathcal{E}_{\text{LHY}}}{\partial \rho_i}
        \bigg]\psi_i (\vec{r},t),
    \end{aligned}
\end{equation}
where $\mathcal{H}_i$ is the Hamiltonian for the component $i$.
The total number of atoms in the droplet is $N = N_1 + N_2$, with $N_i$ being 
the number of atoms of the $i$-th component. The optimal ratio of atom numbers 
in the ground state, given by
\begin{equation}\label{eq:optimal}
\frac{N_1}{N_2} = \sqrt{\frac{g_{22}}{g_{11}}},
\end{equation}
as derived in Ref.~\cite{petrov_quantum_2015}, is maintained. This ratio was 
confirmed to be optimal by diffusion Monte Carlo (DMC) 
calculations~\cite{cikojević2021abinitio}.

The impurity atom, added to the droplet, is a ${}^{41}$K atom in the hyperfine 
state $\ket{F=1, m_F = 0}$, 
and we shall label it with the index 3. For the density functional approach, we 
assume that the impurity interacts with the droplet only at the mean-field 
level, which results in the Gross-Pitaevskii equation for the impurity, 
\begin{equation} \label{eq:eGPE3}
    \begin{aligned}
        &i\hbar\frac{\partial\psi_3(\vec{r},t)}{\partial t} 
        = \mathcal{H}_3\psi_3 (\vec{r},t)
        = \bigg[\frac{-\hbar^2}{2m_3}\nabla^2 + \frac{1}{2}m_3 \omega_{3,z}^2 z^2\\
        &+ g_{13}|\psi_1(\vec{r},t)|^2
        + g_{23}|\psi_2(\vec{r},t)|^2
        \bigg]\psi_3 (\vec{r},t).
    \end{aligned}
\end{equation}
The density functional theory approach is composed of solving equations \eqref{eq:eGPE} and \eqref{eq:eGPE3} in imaginary time, using a second order algorithm.

The scattering lengths for the host droplet are taken from 
Ref.~\cite{Cikojevic_KRb}  $a_{11} = 65\,a_0$, $a_{12} = -95\,a_0$, and $a_{22} 
= 100.4\,a_0$; while the scattering length of the K-Impurity pair is kept at 
$a_{13} = 62\,a_0$, as it is essentially constant  $a_{13} \simeq a_{11}$
~\cite{bighin_impurity_2022}. We take $a_{23}$ as a variable parameter to 
explore the behavior under different interactions. Still, a realistic set 
example would be to take $a_{23} = -200\,a_0$, as was done 
in Ref.~\cite{bighin_impurity_2022}.

\section{Quantum Monte Carlo}
We modeled the droplets using the diffusion Monte Carlo method, which has 
been extensively used to date to study Bose-Bose 
liquids~\cite{cikojevic2018,cikojevic2019,cikojevic_finite-range_2020,
Cikojevic_KRb,vranjesmarkic_2026}. In DMC, one stochastically solves the 
Schrödinger equation in imaginary time ($\tau=it/\hbar$) 
\begin{equation}
    -\frac{\partial \Psi(\vec{R},t)}{\partial \tau} = 
(H-E_\text{R})\Psi(\vec{R},t)  \ ,
\label{Schrodinger}
\end{equation}
with $E_\text{R}$ a reference energy. In the limit $\tau \to \infty$ 
Eq. (\ref{Schrodinger}) yields the lowest, ground-state energy 
eigenvalue within some statistical noise. 

The Hamiltonian of the pure K-Rb droplets is given by
\begin{equation}
    \begin{aligned}
        H &= \sum_{i=1}^{M} \frac{-\hbar^2}{2m_i} \nabla_i^2
          + \sum_{i=1}^{M} V_{\text{ext}}(z_i) \\
        &+ \frac{1}{2} 
\sum_{\alpha,\beta=1}^{n} \sum_{i_\alpha=1}^{N_\alpha} 
\sum_{\substack{j_\beta=1\\i_\alpha\neq j_{\alpha=\beta}}}^{N_\beta} V^{(\alpha,\beta)}(r_{i_\alpha j_\beta}),
    \end{aligned}
    \label{eq:H}
\end{equation}
where  $M=N=N_1+N_2$, and $n=2$. Instead, for droplets with an 
impurity (K-Rb-I) $M=N+1$ and $n=3$. In Eq. (\ref{eq:H}),
\begin{equation}
    V_{\text{ext}}(z_i) = \frac{m_i \omega_{i,z}^2 z_i^2}{2}, \quad 
\omega_{i,z} = \hbar / (m_i a_{z}^2) \ ,  
\label{harmonic}
\end{equation}
is an harmonic confining potential acting on all the particles, including the 
impurity, and
 $V^{\alpha,\beta}(r)$ are the interaction potentials between the different 
pairs of particles. For them, we use soft sphere and square well potentials 
that reproduce the scattering lengths and effective ranges of a K-Rb droplet, 
as in Ref. \cite{Cikojevic_KRb},
\begin{equation}
    V^{\alpha,\beta}(r) = \begin{cases}
        \pm V_0, & r \le R_0, \\
        0, & r > R_0.
    \end{cases}
\end{equation}
We use importance sampling via a trial wave function composed as a product of Jastrow factors and harmonic oscillator eigenfunctions, which for droplets with impurity are given by
\begin{equation}
    \begin{aligned}
        \Psi(\mathbf{R}) = &\prod_{i<j}^{N_1} f^{(1,1)}(r_{ij}) \prod_{i<j}^{N_2} f^{(2,2)}(r_{ij}) \prod_{i,j}^{N_1,N_2} f^{(1,2)}(r_{ij})\\ 
        \times &\prod_{i}^{N_1} f^{(1,3)}(r_{i3})\prod_{i}^{N_2} 
f^{(2,3)}(r_{i3})\prod_{i}^{N+1} \phi(z_i) \ ,
    \end{aligned}
\end{equation}
where the pair correlation functions $f^{(\alpha, \beta)}_{i,j}(r)$ are taken to be
\begin{equation}
    f^{(\alpha, \beta)}_{i,j}(r) = \begin{cases}
        A f_\text{2b}(r), & r < R^{(\alpha, \beta)}, \\
        B \exp\left(-\frac{C}{r} + \frac{D}{r^2} - sr\right), & R^{(\alpha, \beta)} \le r < R^{(\alpha, \beta)}_1,\\
        E \exp(-sr), & r \ge R^{(\alpha, \beta)}_1 \ ,
    \end{cases}
    \label{two-body}
\end{equation}
while $\phi(z_i)$ are gaussian ground eigenstates of the confining harmonic 
potential (\ref{harmonic}). In Eq. (\ref{two-body}), $f_\text{2b}(r)$ is the 
wave function of the two-body problem. 
$A$, $B$, $C$, $D$, and $E$ are constants determined by continuity conditions of 
the ansatz and its first derivative at the matching points $R^{(\alpha, 
\beta)}$. These matching points ($R^{(\alpha, \beta)}$ and $R^{(\alpha, 
\beta)}_1$) are variational parameters that for most droplets range from 100 $a_{11}$ to 400 
$a_{11}$. For droplets near the self-binding threshold, the upper limit is an order of magnitude larger. Optimal values of variational parameter $s$ range from $2\times10^{-5}\;a_{11}^{-1}$ to $2\times10^{-3}\;a_{11}^{-1}$.

Time-step analysis was performed for several cluster sizes, leading to an 
optimal value $\Delta t=2\, m_\text{K}a_{11}^2/\hbar^2$, which was 
used for all remaining calculations. This time-step gives results for the energy 
equal to the ones with $\Delta t\rightarrow 0$, within statistical errorbars. 
The number of walkers was in the range $n_\text{w} =100$~--~$4000$ depending on 
the number of particles in the droplet.

\section{\label{sec:R}Results}

\begin{figure}[t]
    \centering
    \includegraphics[width=\linewidth]{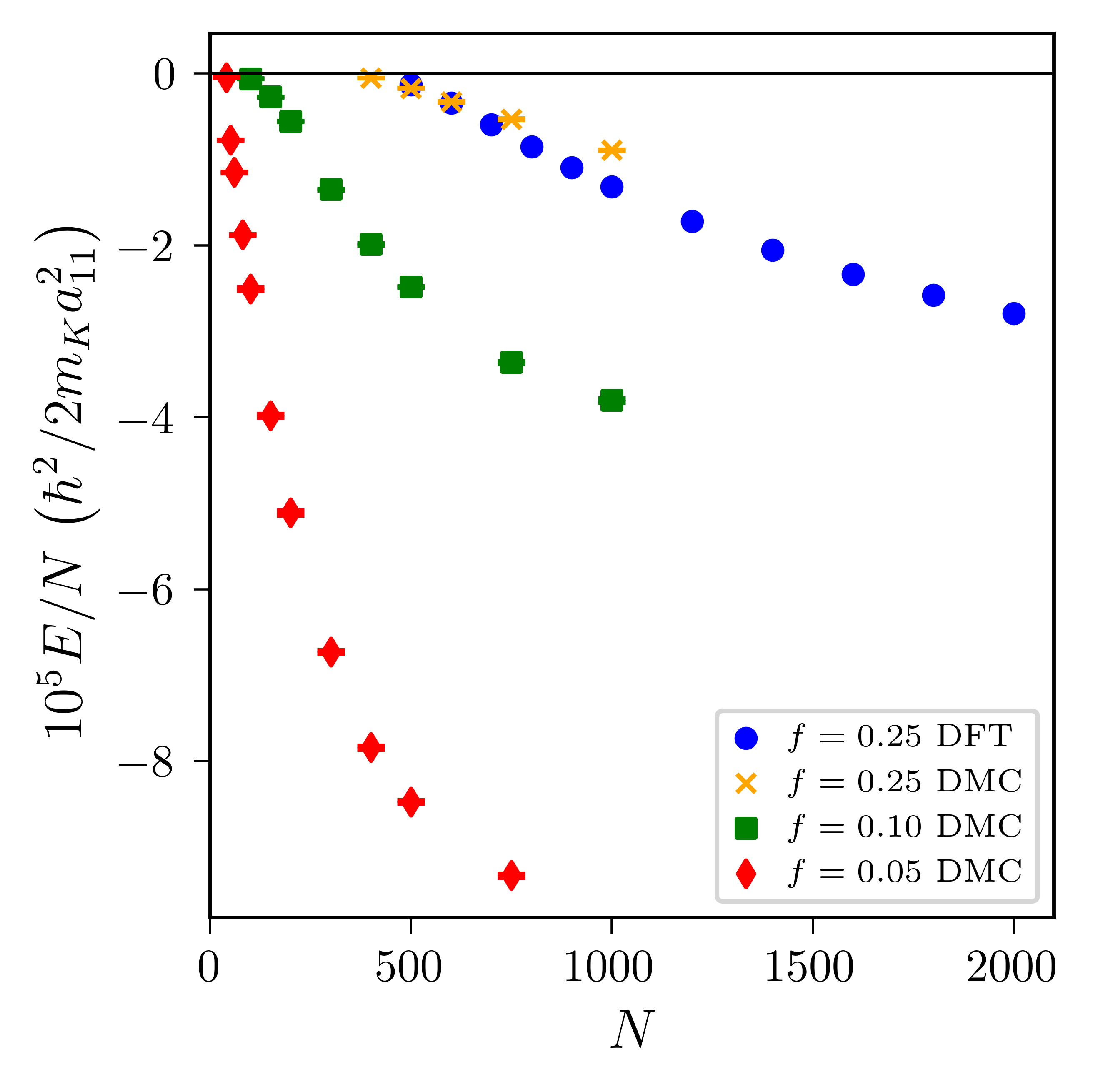}
    \caption{\label{fig:En_KRb} Energy per particle of K-Rb droplets as a function of droplet size for several squeezing strengths, obtained by DMC and DFT calculations.}
\end{figure}

We first present results for the pure K-Rb droplets, which have not been studied 
in 
quasi-2D confinement so far. In Fig.~\ref{fig:En_KRb}, we show the energy 
per particle as a function of the number of particles in the droplet for 
several squeezing strengths, comparing DMC and DFT predictions. The DMC 
calculations were feasible only for smaller droplets, typically up to 750 atoms, 
while the DFT calculations could be reliably performed only for $f \ge 0.25$. 
In $^{39}$K droplets, for the latter confinement both the equilibrium energy 
and density could be reliably predicted with the 3D MF+LHY functional, while 
for stronger confinements they started to increasingly 
differ~\cite{vranjesmarkic_2026}. In the case of $f=0.25$, the DMC energies are 
close to the MF+LHY results, but predict somewhat lower self-biding for larger 
droplets. We observe a significant increase in self-biding with increased 
squeezing, which causes the critical atom number to decrease from 
$N_c=400$, in the case of $f=0.25$, to 40 when $f=0.05$. 
It is interesting to compare these critical numbers with those found for 
potassium droplets under the same squeezing 
potentials~\cite{sanuy_squeezing_2024, vranjesmarkic_2026}, which were 
obtained using only DFT calculations. 
Using a 2D QMC-based functional in $^{39}$K droplets~\cite{vranjesmarkic_2026}, 
for the most 
strongly interacting system, which had the dimensionless interaction parameter 
$\delta g/\sqrt{g_{11}g_{22}} =-0.12 $, the critical number of atoms was found 
to be 1200(30) atoms for $f=0.25$, for $f=0.10$ it was 280(20), and for $f=0.05$ 
it was 84(10) (number within parenthesis being the errorbars).
On the other hand, the K-Rb droplet considered here has $\delta 
g/\sqrt{g_{11}g_{22}}=-0.26$, 
which explains the lower values for the critical atom numbers, when compared to 
the case of homonuclear droplets.

\begin{figure}[t]
    \centering
    \includegraphics[width=\linewidth]{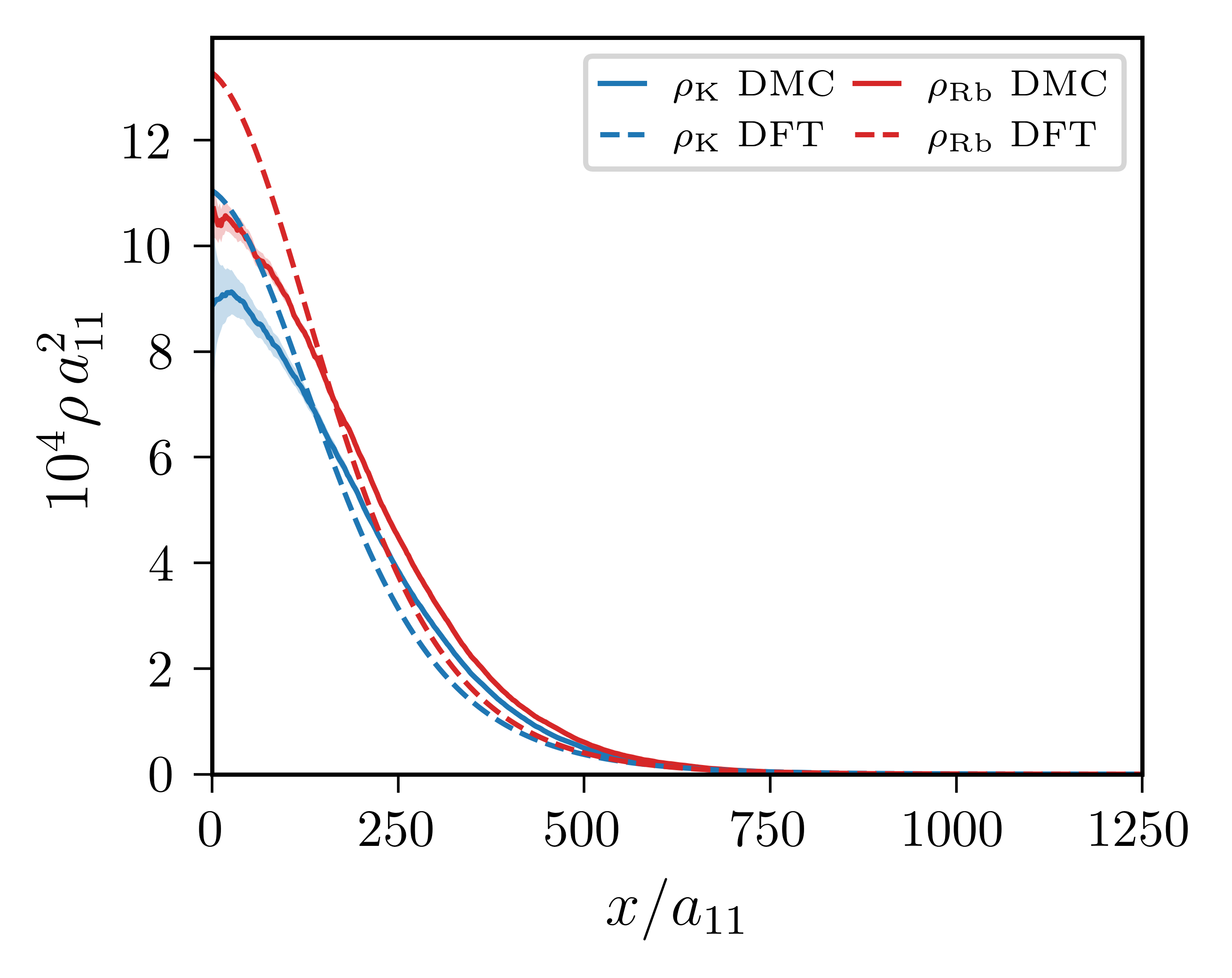}
    \caption{\label{fig:den/KRb} Density profiles of K and Rb components in 
impurity free K-Rb droplets, as calculated by DMC (solid lines) and DFT
(dashed lines). Droplets are made up of $N=500$ atoms at a confinement factor of 
$f=0.25$, corresponding to $a_z = 0.16$ $\mu$m.}
\end{figure}

In Fig.~\ref{fig:den/KRb}, we show the density profiles of a droplet containing $N=500$ atoms at a squeezing factor of $f=0.25$, obtained by integrating along the confinement direction and taking a cut along an axis perpendicular to it. As one can see, the droplet is still far 
from saturation, which occurs around 4000 atoms with the MF+LHY functional. 
Taking into account the statistical uncertainties in the DMC density profiles obtained using pure estimators, the overall agreement with the MF+LHY results is good, although DMC predicts somewhat broader distributions.


\begin{figure}[t]
    \centering
    \includegraphics[width=\linewidth]{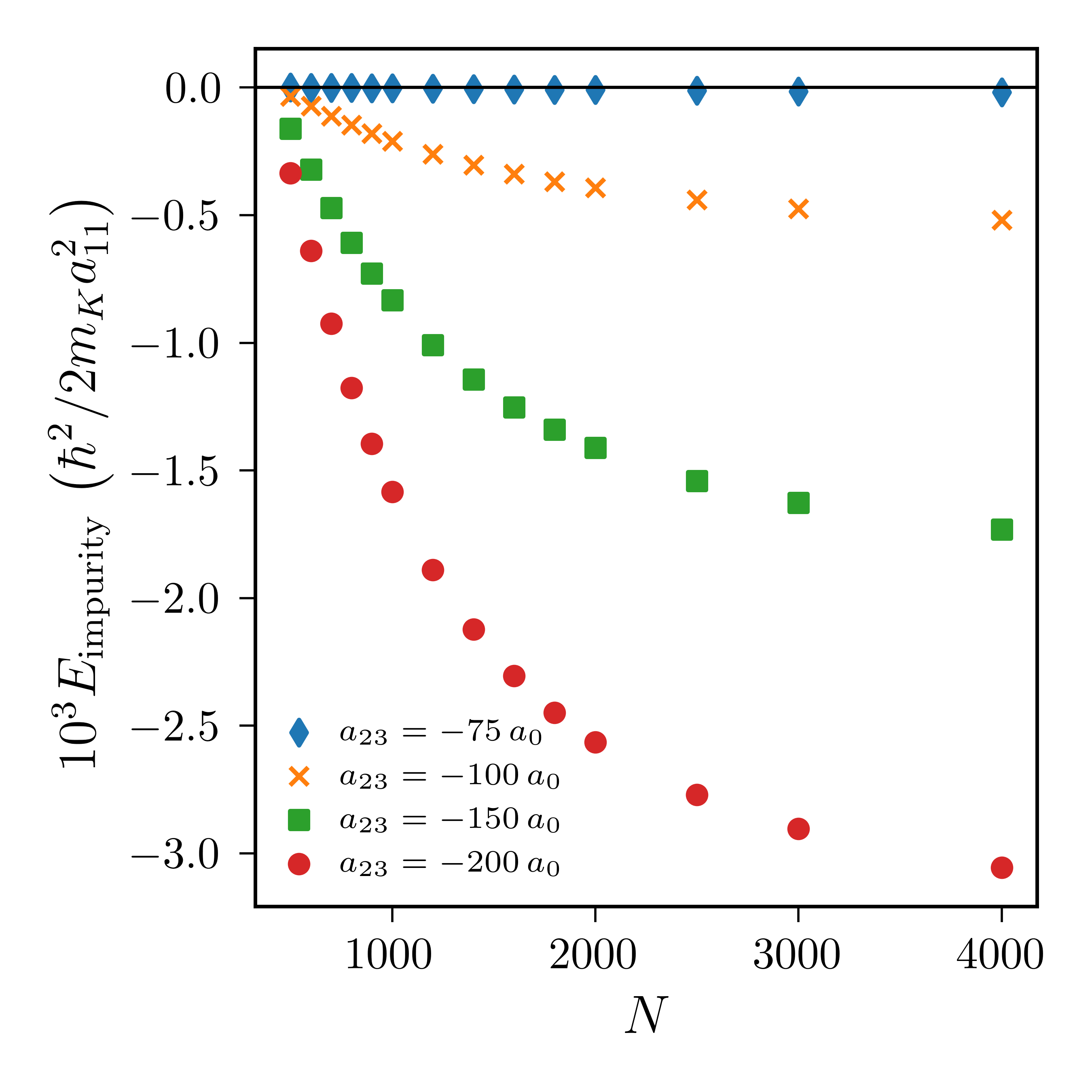}
    \caption{\label{fig:imp/E_DFT} Impurity energy as it changes with the droplet size for different Rb-Impurity scattering lengths $a_{23}$. Squeezing factor is $f=0.25$. $E_\text{impurity}$ is calculated as the difference of self binding energies of the droplet with an impurity and the impurity free droplet, $E_\text{K-Rb-I} - E_\text{K-Rb}$. With more attractive interactions between Rb and impurity, the $|E_\text{impurity}|$ is larger.}
\end{figure}

Next, in Fig.~\ref{fig:imp/E_DFT} we present the impurity energy, 
$E_\text{impurity}$, obtained with DFT. We define the impurity energy as the 
difference between the droplet energy with and without the impurity, i.e., 
$E_\text{K-Rb-I} - E_\text{K-Rb}$. By varying $a_{23}$ between $-200\;a_0$ and $-75\;a_0$, we found that $E_\text{impurity}$ exhibits a strong dependence on the Rb–impurity interaction. For the weakest 
interaction, $a_{23}=-75\;a_0$, the impurity is at the edge of 
binding to the droplet. Concretely, for an impurity in a droplet that contains 
$N=4000$ atoms, the impurity energy at $a_{23}=-75\;a_0$ is $E_\text{impurity} = -1.83\times 
10^{-5}\; \hbar^2/(2m_\text{K}a_{11}^2)$, which is comparable to the energy per 
particle of the impurity-free droplets.
It should be noted that for the strongest interaction, $a_{23}=-200\;a_0$, the 
impurity energy 
is about two orders of magnitude greater than the energy per particle of the 
droplet without the impurity (as can be seen by comparing the energies with 
those in Fig.\ref{fig:En_KRb} for $f=0.25$).

Fixing $a_{23}$ at its most attractive value of $-200\;a_0$, we use DMC to investigate the dependence of the impurity energy on the squeezing strength, focusing primarily on small droplets.

\begin{figure}[t]
    \centering
    \includegraphics[width=\linewidth]{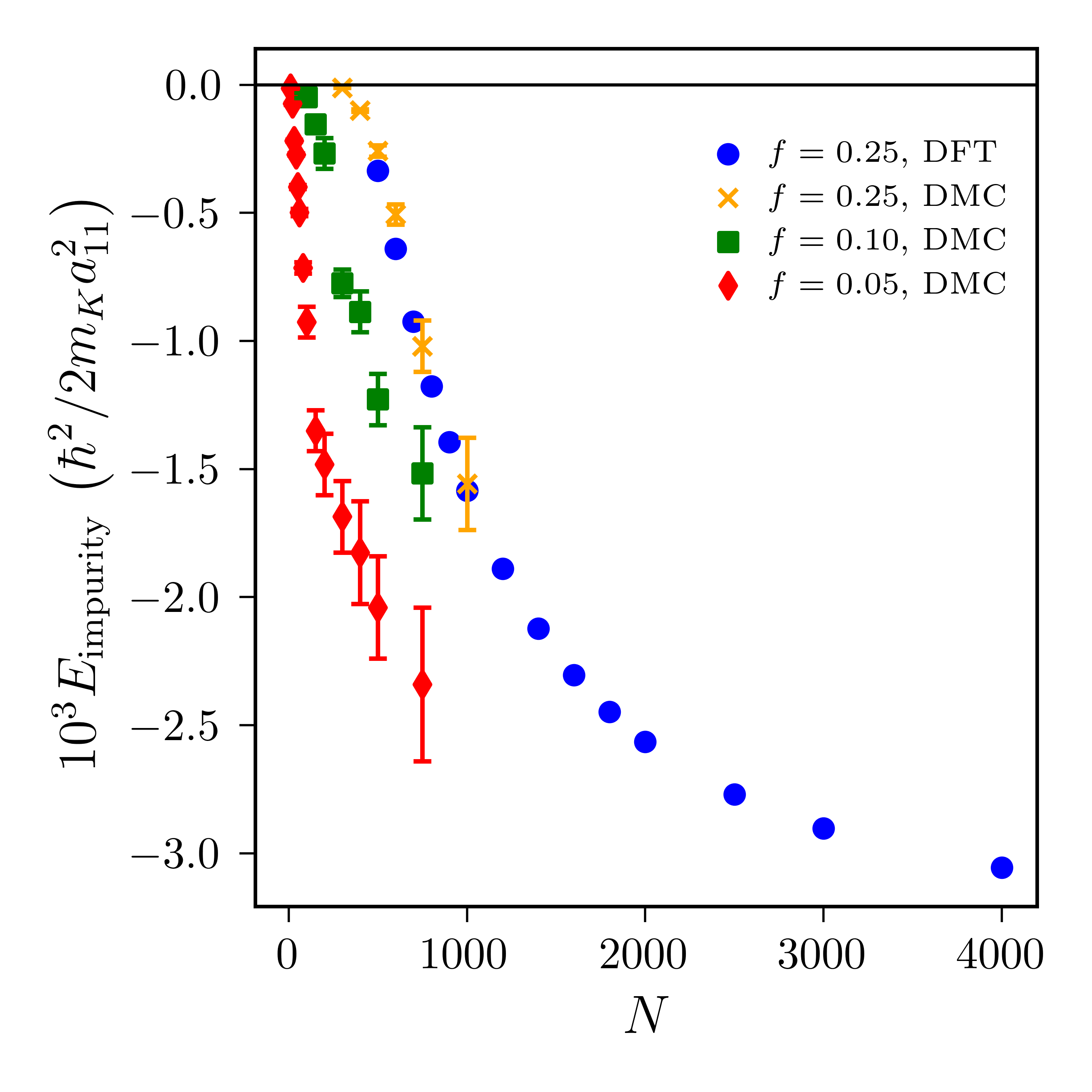}
    \caption{\label{fig:imp/E_QMC} Impurity energy as it changes with the 
droplet size for different squeezing factors $f$, calculated using 
diffusion Monte Carlo, and compared with $f=0.25$ DFT result. The Rb-Impurity 
scattering length is $a_{23} = -200 \,a_0$.}
\end{figure}

The results, presented in Fig.~\ref{fig:imp/E_QMC}, show a significant increase 
of the absolute value of impurity binding energy with increasing confinement strength. 
In the case of $f=0.25$ we compare DMC and DFT, obtaining a nice 
agreement and thus confirming that 
the previous approximation of only taking the mean-field contribution to the 
impurity interactions was not too rough. 
The most 
interesting result is the lowering of the critical number of atoms via the 
addition of an impurity atom. In the case of $f=0.25$ we find that a single 
impurity atom is sufficient to self-bind 300 atoms, as opposed to the 400 needed 
in a pure K-Rb droplet. At $f=0.10$, the critical number drops to 81, while in 
the highest confinement considered, $f=0.05$, even a droplet with 11 atoms is 
self-bound. This indicates that very small droplets may be experimentally 
realized by doping an otherwise gaseous mixture with strongly attractive 
impurities.  

\begin{figure}[t]
    \centering
    \includegraphics[width=\linewidth]{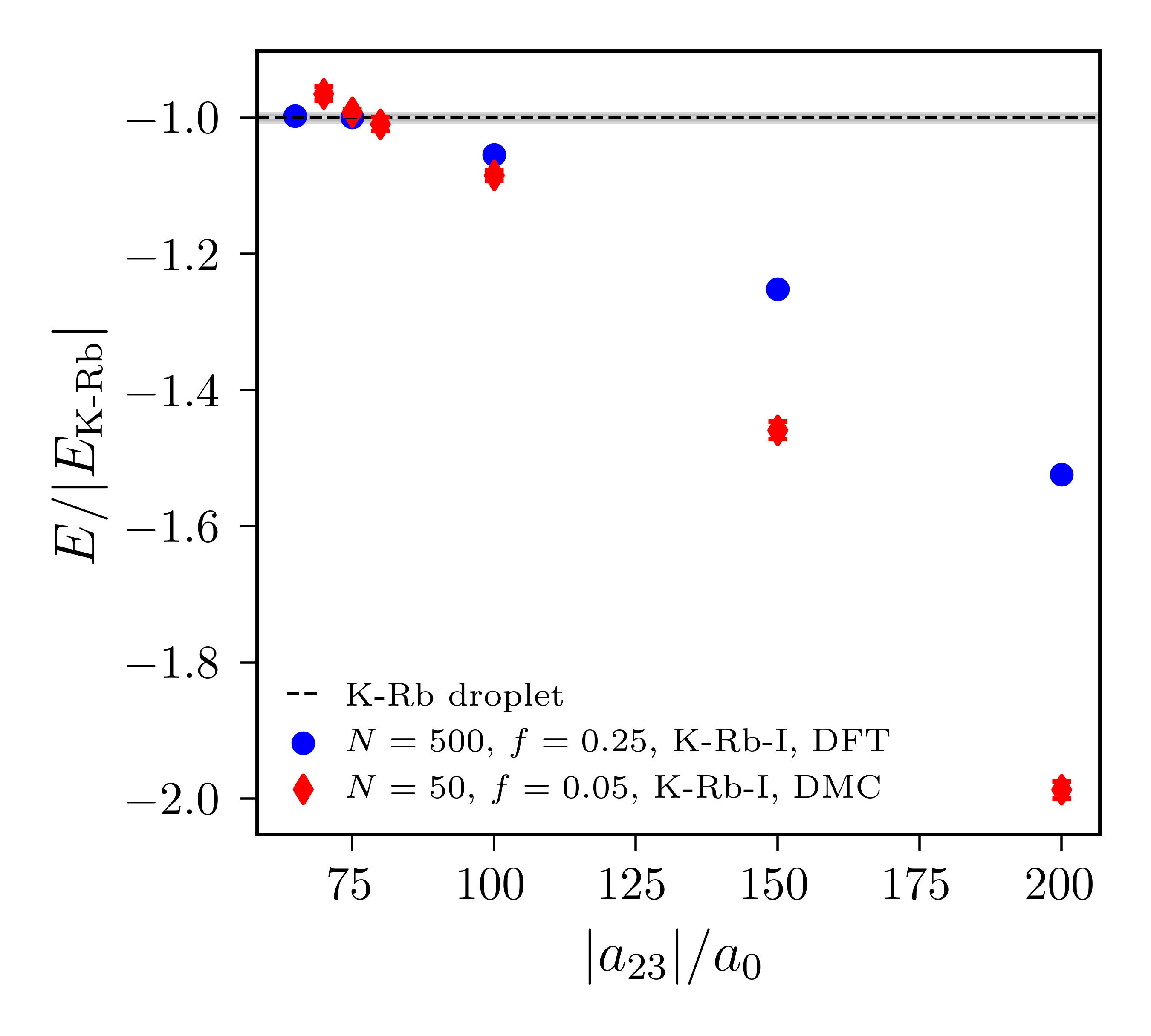}
    \caption{\label{fig:E_I_IF} The energies of droplets with impurities for 
$N=50$ with $f=0.05$, calculated with DMC, and $N=500$ with $f=0.25$, 
calculated by DFT. Energies are scaled by the absolute values of $E_{K-Rb}$. 
}
\end{figure}

We also studied the effect of decreasing the Rb-impurity interaction strength 
in more detail. We 
performed DMC simulations for droplets with $N=50$ in the strongest squeezing 
considered ($f=0.05$) and DFT simulations for $N=500$ at $f=0.25$. We show the 
result in Fig.~\ref{fig:E_I_IF}, where in both cases the energies per particle 
are scaled with absolute values of the impurity-free droplet's energy per 
particle, $E_\text{K-Rb}/N$,  which in the case of $N=50$ equals $-7.75(4)\times 
10^{-6}\; \hbar^2/(2m_\text{K}a_{11}^2)$ and $-1.28\times 10^{-6}\; 
\hbar^2/(2m_\text{K}a_{11}^2)$ in the case of $N=500$.
In both droplets, we observe that the absolute values of the binding energies decrease as the attraction weakens, reaching the 
energy of the droplet without the impurity around $a_{23}=-80\; a_0$. The 
increase in the droplet binding is expected to be more pronounced for the 
smaller droplet, which is clearly observed  in the figure.
To explain the dependence of the impurity binding energy on $a_{23}$, we can 
look at the 
condition $g_{13}\rho_1 + g_{23}\rho_2 < 0$, which, taking into account 
$\rho_1/\rho_2 = \sqrt{g_{22}/g_{11}}$, produces the condition for binding of the impurity to the droplet
\begin{equation}
    a_{23} < - a_{13}\frac{m_2(m_1+m_3)}{m_1(m_2+m_3)}\sqrt{\frac{a_{22}m_1}{a_{11}m_2}}.
\end{equation}
This inequality places the limit around $a_{23} \lesssim -72\; a_0$, which is 
in agreement with our results.

\begin{figure}[t]
    \centering
    \includegraphics[width=\linewidth]{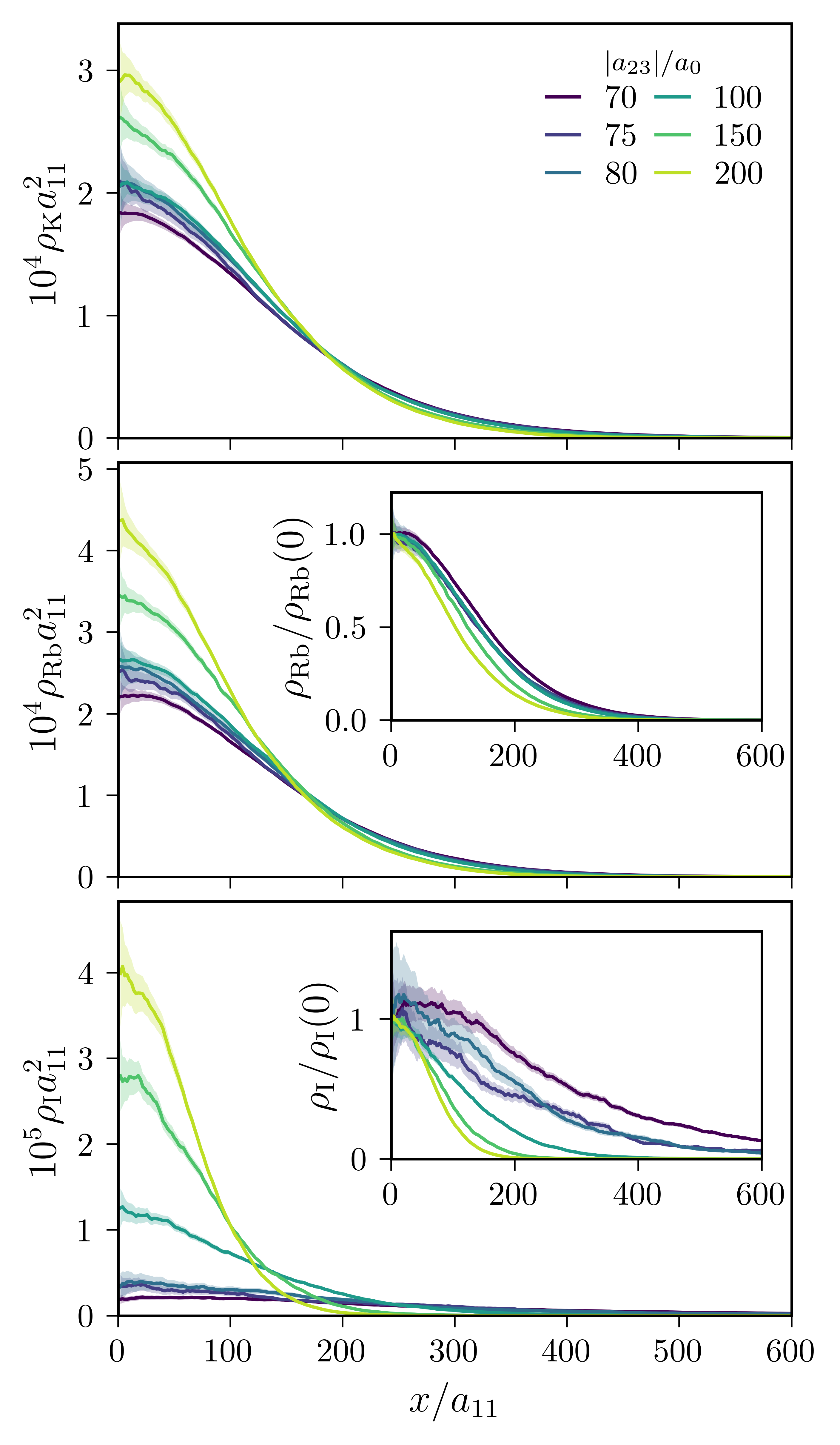}
    \caption{\label{fig:DenI} Density profiles of K, Rb, and impurity components 
of K-Rb-I droplets for different Rb-Impurity scattering lengths, $a_{23}$, 
calculated with DMC. Droplets are made up of $N=50$ atoms at a confinement 
factor of $f=0.05$, corresponding to $a_z = 0.032$ $\mu$m. 
Insets show the densities of Rb and impurity rescaled by their peak value reached in the centre.}
\end{figure}

Adding an attractive impurity increases the self-binding energy of the droplet, 
which is reflected 
in the changes in droplet profiles that occur with the addition. To better 
analyze this feature, we chose a very small droplet made up of 50 atoms, for 
which we are able to obtain unbiased DMC results using pure 
estimators~\cite{pure}. Fig.~\ref{fig:DenI} shows three panels with density 
profiles in the $x$ axis of all components and for different values of 
$a_{23}$. It is clear that, for the strongest interaction, the impurity is 
situated in the center of the droplet. As the interaction strength is reduced, 
the impurity profile widens, producing a decrease of the central density (notice 
that all profiles are normalized to the number of particles of the particular component). 
With weak interactions, the impurity profile extends farther than the K and Rb 
atoms that form the droplet, beyond the range shown in the figures. The density 
profile of the droplet itself is slightly narrower with the strongly interacting 
impurity; however, a more noticeable effect is the significant increase in the 
central density that is exhibited.
It is worth noting that, although the impurity profile widens as we lower the 
interaction strength, 
we do not observe a state where the impurity resides on the surface, i.e., we 
do not observe the Andreev state~\cite{Andreev1966} within the considered 
systems. Bighin \textit{et. al.}~\cite{bighin_impurity_2022} showed that a 
localized surface state is expected for a certain range of $a_{23}$ values 
within experimentally plausible parameter ranges, however for much larger 
droplet sizes than the ones analyzed here. The DMC method does not 
scale well to larger, saturated droplets, while the droplets we studied do not 
have a cleanly defined surface which could hold the impurity. On the other hand, 
our exclusion of beyond mean-field contributions to the impurity interactions 
in DFT prevents us from observing them there. It is interesting to notice that 
Andreev states~\cite{Andreev1966} were observed in small $^3$He-$^4$He 
droplets~\cite{Barranco2006}. However, in that case even the $^4$He dimer is 
self-bound, and the several orders of magnitude larger self-binding is reflected 
in  $^4$He$_N$ droplet profiles which, even for several tens of atoms are 
already not Gaussian, facilitating the formation of $^3$He surface states.


\section{\label{sec:C}Conclusions}

In this work, we have studied K-Rb quantum droplets, confined in one direction, 
in the presence of an impurity with diffusion Monte Carlo and density functional 
theory to ascertain the influence of the impurity on the droplet, particularly 
on the self-binding and density profiles. 

In the weakest confinement considered, we have found mostly good agreement 
between DFT and 
DMC for the energies of the impurity-free droplets, with small 
differences in the corresponding density profiles. A systematic comparison at stronger  confinements is hindered by the lack of the density functional in dimensional crossover for this mixture. Indeed, increasing the confinement, we observe a breakdown of the 3D functional, similar to that previously reported for  $^{39}$K mixtures~\cite{vranjesmarkic_2026}.  On the other hand, although the 2D 
MF+LHY functional should be applicable for the strongest confinement, it requires the knowledge of the effective 2D scattering lengths. The conversion from 3D to 2D scattering 
lengths described in Ref. ~\onlinecite{Petrov2001} assumes identical confinement for all species, which is 
not the case in the studied system.

Adding  a potassium $^{41}$K atom in a different 
hyperfine state, acting as an attractive impurity, 
substantially enhances the binding of the droplet, thereby reducing the critical atom number required to form a stable droplet.  This effect becomes increasingly pronounced as the system approaches the 2D regime. Remarkably, at the strongest confinement considered, our DMC calculations predict a self-bound droplet containing only 11 atoms, including the impurity. 
Changing the Rb-impurity interaction, we found that the impurity is bound to 
the droplet for attraction $|a_{23}|\gtrsim 75\;a_0$, across the investigated range of  confinements and particle numbers. 

Weakening the attractive Rb-impurity interaction reduces
the self-binding of the droplet and leads to gradual broadening of the impurity density 
profile. However,  we do not 
observe the formation of a localized  Andreev state at the droplet surface, most likely due to the small atom number and weak self-binding of the droplets considered. Investigating the emergence of such states would require considerably  larger droplets, beyond the computational reach of our present DMC calculations. Alternatively, the binding of the impurity at the liquid surface could be investigated  using a slab  geometry~\cite{Marin05}. 

Overall, our results demonstrate that the interplay between impurity–droplet interactions and external confinement provides an effective means of controlling the stability of quantum droplets, extending their existence to remarkably small atom numbers.

\begin{acknowledgments}
We acknowledge financial support from the Croatian Science Foundation projects IP-2022-10-6144  and DOK-NPOO-2023-10-5811, European Union (NextGenerationEU) under the Croatian Recovery and Resilience Plan 2021–2026 (NRRP), through the University of Split institutional project IP-UNIST-46 and from Ministerio de Ciencia e
Innovaci\'on MCIN/AEI/10.13039/501100011033
(Spain) under Grant No. PID2023-147469NB-C21.
	The computational resources of UniST-Phy server at the University of Split and supercomputers Supek and Padobran at SRCE in Zagreb were used.
\end{acknowledgments}

%



\begin{thebibliography}{39}%
\makeatletter
\providecommand \@ifxundefined [1]{%
 \@ifx{#1\undefined}
}%
\providecommand \@ifnum [1]{%
 \ifnum #1\expandafter \@firstoftwo
 \else \expandafter \@secondoftwo
 \fi
}%
\providecommand \@ifx [1]{%
 \ifx #1\expandafter \@firstoftwo
 \else \expandafter \@secondoftwo
 \fi
}%
\providecommand \natexlab [1]{#1}%
\providecommand \enquote  [1]{``#1''}%
\providecommand \bibnamefont  [1]{#1}%
\providecommand \bibfnamefont [1]{#1}%
\providecommand \citenamefont [1]{#1}%
\providecommand \href@noop [0]{\@secondoftwo}%
\providecommand \href [0]{\begingroup \@sanitize@url \@href}%
\providecommand \@href[1]{\@@startlink{#1}\@@href}%
\providecommand \@@href[1]{\endgroup#1\@@endlink}%
\providecommand \@sanitize@url [0]{\catcode `\\12\catcode `\$12\catcode
  `\&12\catcode `\#12\catcode `\^12\catcode `\_12\catcode `\%12\relax}%
\providecommand \@@startlink[1]{}%
\providecommand \@@endlink[0]{}%
\providecommand \url  [0]{\begingroup\@sanitize@url \@url }%
\providecommand \@url [1]{\endgroup\@href {#1}{\urlprefix }}%
\providecommand \urlprefix  [0]{URL }%
\providecommand \Eprint [0]{\href }%
\providecommand \doibase [0]{https://doi.org/}%
\providecommand \selectlanguage [0]{\@gobble}%
\providecommand \bibinfo  [0]{\@secondoftwo}%
\providecommand \bibfield  [0]{\@secondoftwo}%
\providecommand \translation [1]{[#1]}%
\providecommand \BibitemOpen [0]{}%
\providecommand \bibitemStop [0]{}%
\providecommand \bibitemNoStop [0]{.\EOS\space}%
\providecommand \EOS [0]{\spacefactor3000\relax}%
\providecommand \BibitemShut  [1]{\csname bibitem#1\endcsname}%
\let\auto@bib@innerbib\@empty
\bibitem [{\citenamefont {Petrov}(2015)}]{petrov_quantum_2015}%
  \BibitemOpen
  \bibfield  {author} {\bibinfo {author} {\bibfnamefont {D.~S.}\ \bibnamefont
  {Petrov}},\ }\bibfield  {title} {\bibinfo {title} {Quantum mechanical
  stabilization of a collapsing {B}ose-{B}ose mixture},\ }\href
  {https://doi.org/10.1103/PhysRevLett.115.155302} {\bibfield  {journal}
  {\bibinfo  {journal} {Phys. Rev. Lett.}\ }\textbf {\bibinfo {volume} {115}},\
  \bibinfo {pages} {155302} (\bibinfo {year} {2015})}\BibitemShut {NoStop}%
\bibitem [{\citenamefont {Cabrera}\ \emph {et~al.}(2018)\citenamefont
  {Cabrera}, \citenamefont {Tanzi}, \citenamefont {Sanz}, \citenamefont
  {Naylor}, \citenamefont {Thomas}, \citenamefont {Cheiney},\ and\
  \citenamefont {Tarruell}}]{cabrera_quantum_2018}%
  \BibitemOpen
  \bibfield  {author} {\bibinfo {author} {\bibfnamefont {C.~R.}\ \bibnamefont
  {Cabrera}}, \bibinfo {author} {\bibfnamefont {L.}~\bibnamefont {Tanzi}},
  \bibinfo {author} {\bibfnamefont {J.}~\bibnamefont {Sanz}}, \bibinfo {author}
  {\bibfnamefont {B.}~\bibnamefont {Naylor}}, \bibinfo {author} {\bibfnamefont
  {P.}~\bibnamefont {Thomas}}, \bibinfo {author} {\bibfnamefont
  {P.}~\bibnamefont {Cheiney}},\ and\ \bibinfo {author} {\bibfnamefont
  {L.}~\bibnamefont {Tarruell}},\ }\bibfield  {title} {\bibinfo {title}
  {Quantum liquid droplets in a mixture of {B}ose-{E}instein condensates},\
  }\href {https://doi.org/10.1126/science.aao5686} {\bibfield  {journal}
  {\bibinfo  {journal} {Science}\ }\textbf {\bibinfo {volume} {359}},\ \bibinfo
  {pages} {301} (\bibinfo {year} {2018})}\BibitemShut {NoStop}%
\bibitem [{\citenamefont {Semeghini}\ \emph {et~al.}(2018)\citenamefont
  {Semeghini}, \citenamefont {Ferioli}, \citenamefont {Masi}, \citenamefont
  {Mazzinghi}, \citenamefont {Wolswijk}, \citenamefont {Minardi}, \citenamefont
  {Modugno}, \citenamefont {Modugno}, \citenamefont {Inguscio},\ and\
  \citenamefont {Fattori}}]{semeghini_self-bound_2018}%
  \BibitemOpen
  \bibfield  {author} {\bibinfo {author} {\bibfnamefont {G.}~\bibnamefont
  {Semeghini}}, \bibinfo {author} {\bibfnamefont {G.}~\bibnamefont {Ferioli}},
  \bibinfo {author} {\bibfnamefont {L.}~\bibnamefont {Masi}}, \bibinfo {author}
  {\bibfnamefont {C.}~\bibnamefont {Mazzinghi}}, \bibinfo {author}
  {\bibfnamefont {L.}~\bibnamefont {Wolswijk}}, \bibinfo {author}
  {\bibfnamefont {F.}~\bibnamefont {Minardi}}, \bibinfo {author} {\bibfnamefont
  {M.}~\bibnamefont {Modugno}}, \bibinfo {author} {\bibfnamefont
  {G.}~\bibnamefont {Modugno}}, \bibinfo {author} {\bibfnamefont
  {M.}~\bibnamefont {Inguscio}},\ and\ \bibinfo {author} {\bibfnamefont
  {M.}~\bibnamefont {Fattori}},\ }\bibfield  {title} {\bibinfo {title}
  {Self-bound quantum droplets of atomic mixtures in free space},\ }\href
  {https://doi.org/10.1103/PhysRevLett.120.235301} {\bibfield  {journal}
  {\bibinfo  {journal} {Phys. Rev. Lett.}\ }\textbf {\bibinfo {volume} {120}},\
  \bibinfo {pages} {235301} (\bibinfo {year} {2018})}\BibitemShut {NoStop}%
\bibitem [{\citenamefont {D'Errico}\ \emph {et~al.}(2019)\citenamefont
  {D'Errico}, \citenamefont {Burchianti}, \citenamefont {Prevedelli},
  \citenamefont {Salasnich}, \citenamefont {Ancilotto}, \citenamefont
  {Modugno}, \citenamefont {Minardi},\ and\ \citenamefont
  {Fort}}]{derrico_observation_2019}%
  \BibitemOpen
  \bibfield  {author} {\bibinfo {author} {\bibfnamefont {C.}~\bibnamefont
  {D'Errico}}, \bibinfo {author} {\bibfnamefont {A.}~\bibnamefont
  {Burchianti}}, \bibinfo {author} {\bibfnamefont {M.}~\bibnamefont
  {Prevedelli}}, \bibinfo {author} {\bibfnamefont {L.}~\bibnamefont
  {Salasnich}}, \bibinfo {author} {\bibfnamefont {F.}~\bibnamefont
  {Ancilotto}}, \bibinfo {author} {\bibfnamefont {M.}~\bibnamefont {Modugno}},
  \bibinfo {author} {\bibfnamefont {F.}~\bibnamefont {Minardi}},\ and\ \bibinfo
  {author} {\bibfnamefont {C.}~\bibnamefont {Fort}},\ }\bibfield  {title}
  {\bibinfo {title} {Observation of quantum droplets in a heteronuclear bosonic
  mixture},\ }\href {https://doi.org/10.1103/PhysRevResearch.1.033155}
  {\bibfield  {journal} {\bibinfo  {journal} {Phys. Rev. Res.}\ }\textbf
  {\bibinfo {volume} {1}},\ \bibinfo {pages} {033155} (\bibinfo {year}
  {2019})}\BibitemShut {NoStop}%
\bibitem [{\citenamefont {Cavicchioli}\ \emph {et~al.}(2025)\citenamefont
  {Cavicchioli}, \citenamefont {Fort}, \citenamefont {Ancilotto}, \citenamefont
  {Modugno}, \citenamefont {Minardi},\ and\ \citenamefont
  {Burchianti}}]{Cavicchioli_2025}%
  \BibitemOpen
  \bibfield  {author} {\bibinfo {author} {\bibfnamefont {L.}~\bibnamefont
  {Cavicchioli}}, \bibinfo {author} {\bibfnamefont {C.}~\bibnamefont {Fort}},
  \bibinfo {author} {\bibfnamefont {F.}~\bibnamefont {Ancilotto}}, \bibinfo
  {author} {\bibfnamefont {M.}~\bibnamefont {Modugno}}, \bibinfo {author}
  {\bibfnamefont {F.}~\bibnamefont {Minardi}},\ and\ \bibinfo {author}
  {\bibfnamefont {A.}~\bibnamefont {Burchianti}},\ }\bibfield  {title}
  {\bibinfo {title} {Dynamical formation of multiple quantum droplets in a
  {B}ose-{B}ose mixture},\ }\href
  {https://doi.org/10.1103/PhysRevLett.134.093401} {\bibfield  {journal}
  {\bibinfo  {journal} {Phys. Rev. Lett.}\ }\textbf {\bibinfo {volume} {134}},\
  \bibinfo {pages} {093401} (\bibinfo {year} {2025})}\BibitemShut {NoStop}%
\bibitem [{\citenamefont {Guo}\ \emph {et~al.}(2021)\citenamefont {Guo},
  \citenamefont {Jia}, \citenamefont {Li}, \citenamefont {Ma}, \citenamefont
  {Hutson}, \citenamefont {Cui},\ and\ \citenamefont {Wang}}]{Guo_2021}%
  \BibitemOpen
  \bibfield  {author} {\bibinfo {author} {\bibfnamefont {Z.}~\bibnamefont
  {Guo}}, \bibinfo {author} {\bibfnamefont {F.}~\bibnamefont {Jia}}, \bibinfo
  {author} {\bibfnamefont {L.}~\bibnamefont {Li}}, \bibinfo {author}
  {\bibfnamefont {Y.}~\bibnamefont {Ma}}, \bibinfo {author} {\bibfnamefont
  {J.~M.}\ \bibnamefont {Hutson}}, \bibinfo {author} {\bibfnamefont
  {X.}~\bibnamefont {Cui}},\ and\ \bibinfo {author} {\bibfnamefont
  {D.}~\bibnamefont {Wang}},\ }\bibfield  {title} {\bibinfo {title}
  {{L}ee-{H}uang-{Y}ang effects in the ultracold mixture of
  {$^{23}\mathrm{Na}$} and {$^{87}\mathrm{Rb}$} with attractive interspecies
  interactions},\ }\href {https://doi.org/10.1103/PhysRevResearch.3.033247}
  {\bibfield  {journal} {\bibinfo  {journal} {Phys. Rev. Res.}\ }\textbf
  {\bibinfo {volume} {3}},\ \bibinfo {pages} {033247} (\bibinfo {year}
  {2021})}\BibitemShut {NoStop}%
\bibitem [{\citenamefont {Sanuy}\ \emph {et~al.}(2024)\citenamefont {Sanuy},
  \citenamefont {Bara{\v{c}}}, \citenamefont {Stipanovi{\'{c}}}, \citenamefont
  {Vranje{\v{s}}~Marki{\'{c}}},\ and\ \citenamefont
  {Boronat}}]{sanuy_squeezing_2024}%
  \BibitemOpen
  \bibfield  {author} {\bibinfo {author} {\bibfnamefont {A.}~\bibnamefont
  {Sanuy}}, \bibinfo {author} {\bibfnamefont {R.}~\bibnamefont {Bara{\v{c}}}},
  \bibinfo {author} {\bibfnamefont {P.}~\bibnamefont {Stipanovi{\'{c}}}},
  \bibinfo {author} {\bibfnamefont {L.}~\bibnamefont
  {Vranje{\v{s}}~Marki{\'{c}}}},\ and\ \bibinfo {author} {\bibfnamefont
  {J.}~\bibnamefont {Boronat}},\ }\bibfield  {title} {\bibinfo {title}
  {Squeezing {B}ose-{B}ose liquid drops},\ }\href
  {https://doi.org/10.1103/PhysRevA.109.013313} {\bibfield  {journal} {\bibinfo
   {journal} {Phys. Rev. A}\ }\textbf {\bibinfo {volume} {109}},\ \bibinfo
  {pages} {013313} (\bibinfo {year} {2024})}\BibitemShut {NoStop}%
\bibitem [{\citenamefont {Vranje{\v{s}}~Marki{\'{c}}}\ \emph
  {et~al.}(2026)\citenamefont {Vranje{\v{s}}~Marki{\'{c}}}, \citenamefont
  {Popari{\'{c}}}, \citenamefont {D{\v{z}}elalija}, \citenamefont
  {Stipanovi{\'{c}}},\ and\ \citenamefont {Boronat}}]{vranjesmarkic_2026}%
  \BibitemOpen
  \bibfield  {author} {\bibinfo {author} {\bibfnamefont {L.}~\bibnamefont
  {Vranje{\v{s}}~Marki{\'{c}}}}, \bibinfo {author} {\bibfnamefont
  {I.}~\bibnamefont {Popari{\'{c}}}}, \bibinfo {author} {\bibfnamefont
  {K.}~\bibnamefont {D{\v{z}}elalija}}, \bibinfo {author} {\bibfnamefont
  {P.}~\bibnamefont {Stipanovi{\'{c}}}},\ and\ \bibinfo {author} {\bibfnamefont
  {J.}~\bibnamefont {Boronat}},\ }\bibfield  {title} {\bibinfo {title}
  {Dimensional crossover in ultradilute {B}ose-{B}ose liquid mixtures},\
  }\bibfield  {journal} {\bibinfo  {journal} {Phys. Rev. Res.}\ }\href
  {https://doi.org/10.1103/zpp2-x8y5} {10.1103/zpp2-x8y5} (\bibinfo {year}
  {2026})\BibitemShut {NoStop}%
\bibitem [{\citenamefont {Petrov}\ and\ \citenamefont
  {Astrakharchik}(2016)}]{Astrakharchik}%
  \BibitemOpen
  \bibfield  {author} {\bibinfo {author} {\bibfnamefont {D.~S.}\ \bibnamefont
  {Petrov}}\ and\ \bibinfo {author} {\bibfnamefont {G.~E.}\ \bibnamefont
  {Astrakharchik}},\ }\bibfield  {title} {\bibinfo {title} {Ultradilute
  low-dimensional liquids},\ }\href
  {https://doi.org/10.1103/PhysRevLett.117.100401} {\bibfield  {journal}
  {\bibinfo  {journal} {Phys. Rev. Lett.}\ }\textbf {\bibinfo {volume} {117}},\
  \bibinfo {pages} {100401} (\bibinfo {year} {2016})}\BibitemShut {NoStop}%
\bibitem [{\citenamefont {Ma}\ and\ \citenamefont
  {Cui}(2025{\natexlab{a}})}]{Ma_Cui_2025}%
  \BibitemOpen
  \bibfield  {author} {\bibinfo {author} {\bibfnamefont {Y.}~\bibnamefont
  {Ma}}\ and\ \bibinfo {author} {\bibfnamefont {X.}~\bibnamefont {Cui}},\
  }\bibfield  {title} {\bibinfo {title} {Shell-shaped quantum droplet in a
  three-component ultracold {B}ose gas},\ }\href
  {https://doi.org/10.1103/PhysRevLett.134.043402} {\bibfield  {journal}
  {\bibinfo  {journal} {Phys. Rev. Lett.}\ }\textbf {\bibinfo {volume} {134}},\
  \bibinfo {pages} {043402} (\bibinfo {year} {2025}{\natexlab{a}})}\BibitemShut
  {NoStop}%
\bibitem [{\citenamefont {Ancilotto}(2025{\natexlab{a}})}]{Ancilotto_comment}%
  \BibitemOpen
  \bibfield  {author} {\bibinfo {author} {\bibfnamefont {F.}~\bibnamefont
  {Ancilotto}},\ }\bibfield  {title} {\bibinfo {title} {Comment on
  ``{S}hell-shaped quantum droplet in a three-component ultracold {B}ose
  gas''},\ }\href {https://doi.org/10.1103/ycst-x8d5} {\bibfield  {journal}
  {\bibinfo  {journal} {Phys. Rev. Lett.}\ }\textbf {\bibinfo {volume} {135}},\
  \bibinfo {pages} {159301} (\bibinfo {year} {2025}{\natexlab{a}})}\BibitemShut
  {NoStop}%
\bibitem [{\citenamefont {Ma}\ and\ \citenamefont
  {Cui}(2025{\natexlab{b}})}]{Ma_Cui_reply}%
  \BibitemOpen
  \bibfield  {author} {\bibinfo {author} {\bibfnamefont {Y.}~\bibnamefont
  {Ma}}\ and\ \bibinfo {author} {\bibfnamefont {X.}~\bibnamefont {Cui}},\
  }\bibfield  {title} {\bibinfo {title} {{M}a and {C}ui reply:},\ }\href
  {https://doi.org/10.1103/wcfn-lyb8} {\bibfield  {journal} {\bibinfo
  {journal} {Phys. Rev. Lett.}\ }\textbf {\bibinfo {volume} {135}},\ \bibinfo
  {pages} {189301} (\bibinfo {year} {2025}{\natexlab{b}})}\BibitemShut
  {NoStop}%
\bibitem [{\citenamefont {Ancilotto}(2026)}]{Ancilotto_2026}%
  \BibitemOpen
  \bibfield  {author} {\bibinfo {author} {\bibfnamefont {F.}~\bibnamefont
  {Ancilotto}},\ }\bibfield  {title} {\bibinfo {title} {Wetting of quantum
  fluids: {A} route to free-standing shell-shaped quantum droplets},\ }\href
  {https://doi.org/10.1103/lzmy-gwp3} {\bibfield  {journal} {\bibinfo
  {journal} {Phys. Rev. A}\ }\textbf {\bibinfo {volume} {114}},\ \bibinfo
  {pages} {013317} (\bibinfo {year} {2026})}\BibitemShut {NoStop}%
\bibitem [{\citenamefont {Ancilotto}(2025{\natexlab{b}})}]{Ancilotto_2025}%
  \BibitemOpen
  \bibfield  {author} {\bibinfo {author} {\bibfnamefont {F.}~\bibnamefont
  {Ancilotto}},\ }\bibfield  {title} {\bibinfo {title} {Quantum diatomic chain:
  {A} supersolid structure in a three-component {B}ose mixture},\ }\href
  {https://doi.org/10.1103/vyjv-bfgm} {\bibfield  {journal} {\bibinfo
  {journal} {Phys. Rev. A}\ }\textbf {\bibinfo {volume} {112}},\ \bibinfo
  {pages} {063317} (\bibinfo {year} {2025}{\natexlab{b}})}\BibitemShut
  {NoStop}%
\bibitem [{\citenamefont {Englezos}\ \emph {et~al.}(2025)\citenamefont
  {Englezos}, \citenamefont {Schmelcher},\ and\ \citenamefont
  {Mistakidis}}]{Englezos_2025}%
  \BibitemOpen
  \bibfield  {author} {\bibinfo {author} {\bibfnamefont {I.}~\bibnamefont
  {Englezos}}, \bibinfo {author} {\bibfnamefont {P.}~\bibnamefont
  {Schmelcher}},\ and\ \bibinfo {author} {\bibfnamefont {S.~I.}\ \bibnamefont
  {Mistakidis}},\ }\bibfield  {title} {\bibinfo {title} {Multicomponent
  one-dimensional quantum droplets across the mean-field stability regime},\
  }\href {https://doi.org/10.21468/SciPostPhys.19.5.133} {\bibfield  {journal}
  {\bibinfo  {journal} {SciPost Phys.}\ }\textbf {\bibinfo {volume} {19}},\
  \bibinfo {pages} {133} (\bibinfo {year} {2025})}\BibitemShut {NoStop}%
\bibitem [{\citenamefont {Englezos}\ \emph {et~al.}(2026)\citenamefont
  {Englezos}, \citenamefont {Charalampidis}, \citenamefont {Schmelcher},\ and\
  \citenamefont {Mistakidis}}]{Englezos_2026}%
  \BibitemOpen
  \bibfield  {author} {\bibinfo {author} {\bibfnamefont {I.~A.}\ \bibnamefont
  {Englezos}}, \bibinfo {author} {\bibfnamefont {E.~G.}\ \bibnamefont
  {Charalampidis}}, \bibinfo {author} {\bibfnamefont {P.}~\bibnamefont
  {Schmelcher}},\ and\ \bibinfo {author} {\bibfnamefont {S.~I.}\ \bibnamefont
  {Mistakidis}},\ }\bibfield  {title} {\bibinfo {title} {Stability and mixed
  phases of three-component droplets in one dimension},\ }\href
  {https://doi.org/10.1103/ppf6-ccsb} {\bibfield  {journal} {\bibinfo
  {journal} {Phys. Rev. A}\ }\textbf {\bibinfo {volume} {114}},\ \bibinfo
  {pages} {053304} (\bibinfo {year} {2026})}\BibitemShut {NoStop}%
\bibitem [{\citenamefont {Pelayo}\ \emph {et~al.}(2024)\citenamefont {Pelayo},
  \citenamefont {Fogarty}, \citenamefont {Busch},\ and\ \citenamefont
  {Mistakidis}}]{Pelayo_2024}%
  \BibitemOpen
  \bibfield  {author} {\bibinfo {author} {\bibfnamefont {J.~C.}\ \bibnamefont
  {Pelayo}}, \bibinfo {author} {\bibfnamefont {T.}~\bibnamefont {Fogarty}},
  \bibinfo {author} {\bibfnamefont {T.}~\bibnamefont {Busch}},\ and\ \bibinfo
  {author} {\bibfnamefont {S.~I.}\ \bibnamefont {Mistakidis}},\ }\bibfield
  {title} {\bibinfo {title} {Phases and dynamics of few fermionic impurities
  immersed in two-dimensional boson droplets},\ }\href
  {https://doi.org/10.1103/PhysRevResearch.6.033219} {\bibfield  {journal}
  {\bibinfo  {journal} {Phys. Rev. Res.}\ }\textbf {\bibinfo {volume} {6}},\
  \bibinfo {pages} {033219} (\bibinfo {year} {2024})}\BibitemShut {NoStop}%
\bibitem [{\citenamefont {Landau}\ and\ \citenamefont
  {Pekar}(1948)}]{landau1948effective}%
  \BibitemOpen
  \bibfield  {author} {\bibinfo {author} {\bibfnamefont {L.~D.}\ \bibnamefont
  {Landau}}\ and\ \bibinfo {author} {\bibfnamefont {S.~I.}\ \bibnamefont
  {Pekar}},\ }\bibfield  {title} {\bibinfo {title} {Effective mass of a
  polaron},\ }\href@noop {} {\bibfield  {journal} {\bibinfo  {journal} {J. Exp.
  Theor. Phys.}\ }\textbf {\bibinfo {volume} {18}},\ \bibinfo {pages} {419}
  (\bibinfo {year} {1948})},\ \bibinfo {note} {original Russian publication:
  Zh. Eksp. Teor. Fiz. 18, 419 (1948)}\BibitemShut {NoStop}%
\bibitem [{\citenamefont {Grusdt}\ \emph {et~al.}(2025)\citenamefont {Grusdt},
  \citenamefont {Mostaan}, \citenamefont {Demler},\ and\ \citenamefont
  {Ardila}}]{Grusdt_2025}%
  \BibitemOpen
  \bibfield  {author} {\bibinfo {author} {\bibfnamefont {F.}~\bibnamefont
  {Grusdt}}, \bibinfo {author} {\bibfnamefont {N.}~\bibnamefont {Mostaan}},
  \bibinfo {author} {\bibfnamefont {E.}~\bibnamefont {Demler}},\ and\ \bibinfo
  {author} {\bibfnamefont {L.~A.~P.}\ \bibnamefont {Ardila}},\ }\bibfield
  {title} {\bibinfo {title} {Impurities and polarons in bosonic quantum gases:
  a review on recent progress},\ }\href
  {https://doi.org/10.1088/1361-6633/add94b} {\bibfield  {journal} {\bibinfo
  {journal} {Rep. Prog. Phys.}\ }\textbf {\bibinfo {volume} {88}},\ \bibinfo
  {pages} {066401} (\bibinfo {year} {2025})}\BibitemShut {NoStop}%
\bibitem [{\citenamefont {Massignan}\ \emph {et~al.}(2026)\citenamefont
  {Massignan}, \citenamefont {Schmidt}, \citenamefont {Astrakharchik},
  \citenamefont {{\.{I}}mamoglu}, \citenamefont {Zwierlein}, \citenamefont
  {Arlt},\ and\ \citenamefont {Bruun}}]{Massignan_2026}%
  \BibitemOpen
  \bibfield  {author} {\bibinfo {author} {\bibfnamefont {P.}~\bibnamefont
  {Massignan}}, \bibinfo {author} {\bibfnamefont {R.}~\bibnamefont {Schmidt}},
  \bibinfo {author} {\bibfnamefont {G.~E.}\ \bibnamefont {Astrakharchik}},
  \bibinfo {author} {\bibfnamefont {A.}~\bibnamefont {{\.{I}}mamoglu}},
  \bibinfo {author} {\bibfnamefont {M.}~\bibnamefont {Zwierlein}}, \bibinfo
  {author} {\bibfnamefont {J.~J.}\ \bibnamefont {Arlt}},\ and\ \bibinfo
  {author} {\bibfnamefont {G.~M.}\ \bibnamefont {Bruun}},\ }\bibfield  {title}
  {\bibinfo {title} {Polarons in atomic gases and two-dimensional
  semiconductors},\ }\href {https://doi.org/10.1103/4nng-bb9z} {\bibfield
  {journal} {\bibinfo  {journal} {Rev. Mod. Phys.}\ }\textbf {\bibinfo {volume}
  {98}},\ \bibinfo {pages} {035002} (\bibinfo {year} {2026})}\BibitemShut
  {NoStop}%
\bibitem [{\citenamefont {Compagno}\ \emph {et~al.}(2017)\citenamefont
  {Compagno}, \citenamefont {De~Chiara}, \citenamefont {Angelakis},\ and\
  \citenamefont {Palma}}]{compagno2017tunable}%
  \BibitemOpen
  \bibfield  {author} {\bibinfo {author} {\bibfnamefont {E.}~\bibnamefont
  {Compagno}}, \bibinfo {author} {\bibfnamefont {G.}~\bibnamefont {De~Chiara}},
  \bibinfo {author} {\bibfnamefont {D.~G.}\ \bibnamefont {Angelakis}},\ and\
  \bibinfo {author} {\bibfnamefont {G.~M.}\ \bibnamefont {Palma}},\ }\bibfield
  {title} {\bibinfo {title} {Tunable polarons in {B}ose-{E}instein
  condensates},\ }\href {https://doi.org/10.1038/s41598-017-02398-5} {\bibfield
   {journal} {\bibinfo  {journal} {Sci. Rep.}\ }\textbf {\bibinfo {volume}
  {7}},\ \bibinfo {pages} {2355} (\bibinfo {year} {2017})}\BibitemShut
  {NoStop}%
\bibitem [{\citenamefont {Keiler}\ \emph {et~al.}(2021)\citenamefont {Keiler},
  \citenamefont {Mistakidis},\ and\ \citenamefont
  {Schmelcher}}]{keiler_polarons_2021}%
  \BibitemOpen
  \bibfield  {author} {\bibinfo {author} {\bibfnamefont {K.}~\bibnamefont
  {Keiler}}, \bibinfo {author} {\bibfnamefont {S.~I.}\ \bibnamefont
  {Mistakidis}},\ and\ \bibinfo {author} {\bibfnamefont {P.}~\bibnamefont
  {Schmelcher}},\ }\bibfield  {title} {\bibinfo {title} {Polarons and their
  induced interactions in highly imbalanced triple mixtures},\ }\href
  {https://doi.org/10.1103/PhysRevA.104.L031301} {\bibfield  {journal}
  {\bibinfo  {journal} {Phys. Rev. A}\ }\textbf {\bibinfo {volume} {104}},\
  \bibinfo {pages} {L031301} (\bibinfo {year} {2021})}\BibitemShut {NoStop}%
\bibitem [{\citenamefont {Ashida}\ \emph {et~al.}(2018)\citenamefont {Ashida},
  \citenamefont {Schmidt}, \citenamefont {Tarruell},\ and\ \citenamefont
  {Demler}}]{Ashida2018}%
  \BibitemOpen
  \bibfield  {author} {\bibinfo {author} {\bibfnamefont {Y.}~\bibnamefont
  {Ashida}}, \bibinfo {author} {\bibfnamefont {R.}~\bibnamefont {Schmidt}},
  \bibinfo {author} {\bibfnamefont {L.}~\bibnamefont {Tarruell}},\ and\
  \bibinfo {author} {\bibfnamefont {E.}~\bibnamefont {Demler}},\ }\bibfield
  {title} {\bibinfo {title} {Many-body interferometry of magnetic polaron
  dynamics},\ }\href {https://doi.org/10.1103/PhysRevB.97.060302} {\bibfield
  {journal} {\bibinfo  {journal} {Phys. Rev. B}\ }\textbf {\bibinfo {volume}
  {97}},\ \bibinfo {pages} {060302} (\bibinfo {year} {2018})}\BibitemShut
  {NoStop}%
\bibitem [{\citenamefont {Boudjem{\^{a}}a}\ \emph {et~al.}(2020)\citenamefont
  {Boudjem{\^{a}}a}, \citenamefont {Guebli}, \citenamefont {Sekmane},\ and\
  \citenamefont {Khlifa-Karfa}}]{Boudjemaa_2020}%
  \BibitemOpen
  \bibfield  {author} {\bibinfo {author} {\bibfnamefont {A.}~\bibnamefont
  {Boudjem{\^{a}}a}}, \bibinfo {author} {\bibfnamefont {N.}~\bibnamefont
  {Guebli}}, \bibinfo {author} {\bibfnamefont {M.}~\bibnamefont {Sekmane}},\
  and\ \bibinfo {author} {\bibfnamefont {S.}~\bibnamefont {Khlifa-Karfa}},\
  }\bibfield  {title} {\bibinfo {title} {Breathing modes of repulsive polarons
  in {B}ose-{B}ose mixtures},\ }\href
  {https://doi.org/10.1088/1361-648X/ab997a} {\bibfield  {journal} {\bibinfo
  {journal} {J. Phys.: Condens. Matter}\ }\textbf {\bibinfo {volume} {32}},\
  \bibinfo {pages} {415401} (\bibinfo {year} {2020})}\BibitemShut {NoStop}%
\bibitem [{\citenamefont {Abdullaev}\ and\ \citenamefont
  {Galimzyanov}(2020)}]{Abdullaev_2020}%
  \BibitemOpen
  \bibfield  {author} {\bibinfo {author} {\bibfnamefont {F.~K.}\ \bibnamefont
  {Abdullaev}}\ and\ \bibinfo {author} {\bibfnamefont {R.~M.}\ \bibnamefont
  {Galimzyanov}},\ }\bibfield  {title} {\bibinfo {title} {Bosonic impurity in a
  one-dimensional quantum droplet in the {B}ose-{B}ose mixture},\ }\href
  {https://doi.org/10.1088/1361-6455/ab9659} {\bibfield  {journal} {\bibinfo
  {journal} {J. Phys. B: At. Mol. Opt. Phys.}\ }\textbf {\bibinfo {volume}
  {53}},\ \bibinfo {pages} {165301} (\bibinfo {year} {2020})}\BibitemShut
  {NoStop}%
\bibitem [{\citenamefont {Diplaris}\ \emph {et~al.}(2026)\citenamefont
  {Diplaris}, \citenamefont {Englezos}, \citenamefont {Theel}, \citenamefont
  {Schmelcher},\ and\ \citenamefont {Mistakidis}}]{diplaris_phases_2026}%
  \BibitemOpen
  \bibfield  {author} {\bibinfo {author} {\bibfnamefont {D.}~\bibnamefont
  {Diplaris}}, \bibinfo {author} {\bibfnamefont {I.~A.}\ \bibnamefont
  {Englezos}}, \bibinfo {author} {\bibfnamefont {F.}~\bibnamefont {Theel}},
  \bibinfo {author} {\bibfnamefont {P.}~\bibnamefont {Schmelcher}},\ and\
  \bibinfo {author} {\bibfnamefont {S.~I.}\ \bibnamefont {Mistakidis}},\
  }\bibfield  {title} {\bibinfo {title} {Phases and dynamics of an impurity
  immersed in one-dimensional quantum droplets},\ }\href
  {https://doi.org/10.3390/e28060626} {\bibfield  {journal} {\bibinfo
  {journal} {Entropy}\ }\textbf {\bibinfo {volume} {28}},\ \bibinfo {pages}
  {626} (\bibinfo {year} {2026})}\BibitemShut {NoStop}%
\bibitem [{\citenamefont {Bighin}\ \emph {et~al.}(2022)\citenamefont {Bighin},
  \citenamefont {Burchianti}, \citenamefont {Minardi},\ and\ \citenamefont
  {Macri}}]{bighin_impurity_2022}%
  \BibitemOpen
  \bibfield  {author} {\bibinfo {author} {\bibfnamefont {G.}~\bibnamefont
  {Bighin}}, \bibinfo {author} {\bibfnamefont {A.}~\bibnamefont {Burchianti}},
  \bibinfo {author} {\bibfnamefont {F.}~\bibnamefont {Minardi}},\ and\ \bibinfo
  {author} {\bibfnamefont {T.}~\bibnamefont {Macri}},\ }\bibfield  {title}
  {\bibinfo {title} {Impurity in a heteronuclear two-component {B}ose
  mixture},\ }\href {https://doi.org/10.1103/PhysRevA.106.023301} {\bibfield
  {journal} {\bibinfo  {journal} {Phys. Rev. A}\ }\textbf {\bibinfo {volume}
  {106}},\ \bibinfo {pages} {023301} (\bibinfo {year} {2022})}\BibitemShut
  {NoStop}%
\bibitem [{\citenamefont {Cikojevi{\'{c}}}\ \emph {et~al.}(2021)\citenamefont
  {Cikojevi{\'{c}}}, \citenamefont {Poli}, \citenamefont {Ancilotto},
  \citenamefont {Vranje{\v{s}}-Marki{\'{c}}},\ and\ \citenamefont
  {Boronat}}]{Cikojevic_KRb}%
  \BibitemOpen
  \bibfield  {author} {\bibinfo {author} {\bibfnamefont {V.}~\bibnamefont
  {Cikojevi{\'{c}}}}, \bibinfo {author} {\bibfnamefont {E.}~\bibnamefont
  {Poli}}, \bibinfo {author} {\bibfnamefont {F.}~\bibnamefont {Ancilotto}},
  \bibinfo {author} {\bibfnamefont {L.}~\bibnamefont
  {Vranje{\v{s}}-Marki{\'{c}}}},\ and\ \bibinfo {author} {\bibfnamefont
  {J.}~\bibnamefont {Boronat}},\ }\bibfield  {title} {\bibinfo {title} {Dilute
  quantum liquid in a {K}-{Rb} {B}ose mixture},\ }\href
  {https://doi.org/10.1103/PhysRevA.104.033319} {\bibfield  {journal} {\bibinfo
   {journal} {Phys. Rev. A}\ }\textbf {\bibinfo {volume} {104}},\ \bibinfo
  {pages} {033319} (\bibinfo {year} {2021})}\BibitemShut {NoStop}%
\bibitem [{\citenamefont {Popari{\'{c}}}\ \emph {et~al.}(2025)\citenamefont
  {Popari{\'{c}}}, \citenamefont {Vranje{\v{s}}~Marki{\'{c}}},\ and\
  \citenamefont {Boronat}}]{poparic2025}%
  \BibitemOpen
  \bibfield  {author} {\bibinfo {author} {\bibfnamefont {I.}~\bibnamefont
  {Popari{\'{c}}}}, \bibinfo {author} {\bibfnamefont {L.}~\bibnamefont
  {Vranje{\v{s}}~Marki{\'{c}}}},\ and\ \bibinfo {author} {\bibfnamefont
  {J.}~\bibnamefont {Boronat}},\ }\bibfield  {title} {\bibinfo {title} {Empty
  and filled vortices in squeezed {$^{39}\mathrm{K}$} {B}ose-{B}ose liquid
  drops},\ }\href {https://doi.org/10.1103/bvgw-9q78} {\bibfield  {journal}
  {\bibinfo  {journal} {Phys. Rev. A}\ }\textbf {\bibinfo {volume} {112}},\
  \bibinfo {pages} {053317} (\bibinfo {year} {2025})}\BibitemShut {NoStop}%
\bibitem [{\citenamefont {Minardi}\ \emph {et~al.}(2019)\citenamefont
  {Minardi}, \citenamefont {Ancilotto}, \citenamefont {Burchianti},
  \citenamefont {D'Errico}, \citenamefont {Fort},\ and\ \citenamefont
  {Modugno}}]{minardi2019}%
  \BibitemOpen
  \bibfield  {author} {\bibinfo {author} {\bibfnamefont {F.}~\bibnamefont
  {Minardi}}, \bibinfo {author} {\bibfnamefont {F.}~\bibnamefont {Ancilotto}},
  \bibinfo {author} {\bibfnamefont {A.}~\bibnamefont {Burchianti}}, \bibinfo
  {author} {\bibfnamefont {C.}~\bibnamefont {D'Errico}}, \bibinfo {author}
  {\bibfnamefont {C.}~\bibnamefont {Fort}},\ and\ \bibinfo {author}
  {\bibfnamefont {M.}~\bibnamefont {Modugno}},\ }\bibfield  {title} {\bibinfo
  {title} {Effective expression of the {L}ee-{H}uang-{Y}ang energy functional
  for heteronuclear mixtures},\ }\href
  {https://doi.org/10.1103/PhysRevA.100.063636} {\bibfield  {journal} {\bibinfo
   {journal} {Phys. Rev. A}\ }\textbf {\bibinfo {volume} {100}},\ \bibinfo
  {pages} {063636} (\bibinfo {year} {2019})}\BibitemShut {NoStop}%
\bibitem [{\citenamefont {Cikojevi{\'{c}}}(2021)}]{cikojević2021abinitio}%
  \BibitemOpen
  \bibfield  {author} {\bibinfo {author} {\bibfnamefont {V.}~\bibnamefont
  {Cikojevi{\'{c}}}},\ }\href@noop {} {\bibinfo {title} {Ab-initio quantum
  {M}onte {C}arlo study of ultracold atomic mixtures}} (\bibinfo {year}
  {2021}),\ \Eprint {https://arxiv.org/abs/2105.01439} {arXiv:2105.01439
  [cond-mat.quant-gas]} \BibitemShut {NoStop}%
\bibitem [{\citenamefont {Cikojevi{\'{c}}}\ \emph {et~al.}(2018)\citenamefont
  {Cikojevi{\'{c}}}, \citenamefont {D{\v{z}}elalija}, \citenamefont
  {Stipanovi{\'{c}}}, \citenamefont {Vranje{\v{s}}~Marki{\'{c}}},\ and\
  \citenamefont {Boronat}}]{cikojevic2018}%
  \BibitemOpen
  \bibfield  {author} {\bibinfo {author} {\bibfnamefont {V.}~\bibnamefont
  {Cikojevi{\'{c}}}}, \bibinfo {author} {\bibfnamefont {K.}~\bibnamefont
  {D{\v{z}}elalija}}, \bibinfo {author} {\bibfnamefont {P.}~\bibnamefont
  {Stipanovi{\'{c}}}}, \bibinfo {author} {\bibfnamefont {L.}~\bibnamefont
  {Vranje{\v{s}}~Marki{\'{c}}}},\ and\ \bibinfo {author} {\bibfnamefont
  {J.}~\bibnamefont {Boronat}},\ }\bibfield  {title} {\bibinfo {title}
  {Ultradilute quantum liquid drops},\ }\href
  {https://doi.org/10.1103/PhysRevB.97.140502} {\bibfield  {journal} {\bibinfo
  {journal} {Phys. Rev. B}\ }\textbf {\bibinfo {volume} {97}},\ \bibinfo
  {pages} {140502(R)} (\bibinfo {year} {2018})}\BibitemShut {NoStop}%
\bibitem [{\citenamefont {Cikojevi{\'{c}}}\ \emph {et~al.}(2019)\citenamefont
  {Cikojevi{\'{c}}}, \citenamefont {Vranje{\v{s}}~Marki{\'{c}}}, \citenamefont
  {Astrakharchik},\ and\ \citenamefont {Boronat}}]{cikojevic2019}%
  \BibitemOpen
  \bibfield  {author} {\bibinfo {author} {\bibfnamefont {V.}~\bibnamefont
  {Cikojevi{\'{c}}}}, \bibinfo {author} {\bibfnamefont {L.}~\bibnamefont
  {Vranje{\v{s}}~Marki{\'{c}}}}, \bibinfo {author} {\bibfnamefont {G.~E.}\
  \bibnamefont {Astrakharchik}},\ and\ \bibinfo {author} {\bibfnamefont
  {J.}~\bibnamefont {Boronat}},\ }\bibfield  {title} {\bibinfo {title}
  {Universality in ultradilute liquid {B}ose-{B}ose mixtures},\ }\href
  {https://doi.org/10.1103/PhysRevA.99.023618} {\bibfield  {journal} {\bibinfo
  {journal} {Phys. Rev. A}\ }\textbf {\bibinfo {volume} {99}},\ \bibinfo
  {pages} {023618} (\bibinfo {year} {2019})}\BibitemShut {NoStop}%
\bibitem [{\citenamefont {Cikojevi{\'{c}}}\ \emph {et~al.}(2020)\citenamefont
  {Cikojevi{\'{c}}}, \citenamefont {Vranje{\v{s}}~Marki{\'{c}}},\ and\
  \citenamefont {Boronat}}]{cikojevic_finite-range_2020}%
  \BibitemOpen
  \bibfield  {author} {\bibinfo {author} {\bibfnamefont {V.}~\bibnamefont
  {Cikojevi{\'{c}}}}, \bibinfo {author} {\bibfnamefont {L.}~\bibnamefont
  {Vranje{\v{s}}~Marki{\'{c}}}},\ and\ \bibinfo {author} {\bibfnamefont
  {J.}~\bibnamefont {Boronat}},\ }\bibfield  {title} {\bibinfo {title}
  {Finite-range effects in ultradilute quantum drops},\ }\href
  {https://doi.org/10.1088/1367-2630/ab867a} {\bibfield  {journal} {\bibinfo
  {journal} {New J. Phys.}\ }\textbf {\bibinfo {volume} {22}},\ \bibinfo
  {pages} {053045} (\bibinfo {year} {2020})}\BibitemShut {NoStop}%
\bibitem [{\citenamefont {Casulleras}\ and\ \citenamefont
  {Boronat}(1995)}]{pure}%
  \BibitemOpen
  \bibfield  {author} {\bibinfo {author} {\bibfnamefont {J.}~\bibnamefont
  {Casulleras}}\ and\ \bibinfo {author} {\bibfnamefont {J.}~\bibnamefont
  {Boronat}},\ }\bibfield  {title} {\bibinfo {title} {Unbiased estimators in
  quantum {M}onte {C}arlo methods: {A}pplication to liquid
  {$^{4}\mathrm{He}$}},\ }\href {https://doi.org/10.1103/PhysRevB.52.3654}
  {\bibfield  {journal} {\bibinfo  {journal} {Phys. Rev. B}\ }\textbf {\bibinfo
  {volume} {52}},\ \bibinfo {pages} {3654} (\bibinfo {year}
  {1995})}\BibitemShut {NoStop}%
\bibitem [{\citenamefont {Andreev}(1966)}]{Andreev1966}%
  \BibitemOpen
  \bibfield  {author} {\bibinfo {author} {\bibfnamefont {A.~F.}\ \bibnamefont
  {Andreev}},\ }\bibfield  {title} {\bibinfo {title} {Surface tension of weak
  helium isotope solutions},\ }\href@noop {} {\bibfield  {journal} {\bibinfo
  {journal} {Sov. Phys. JETP}\ }\textbf {\bibinfo {volume} {23}},\ \bibinfo
  {pages} {939} (\bibinfo {year} {1966})},\ \bibinfo {note} {{R}ussian
  original: Zh. Eksp. Teor. Fiz. \textbf{50}, 1415 (1966)}\BibitemShut
  {NoStop}%
\bibitem [{\citenamefont {Barranco}\ \emph {et~al.}(2006)\citenamefont
  {Barranco}, \citenamefont {Guardiola}, \citenamefont {Hern{\'{a}}ndez},
  \citenamefont {Mayol}, \citenamefont {Navarro},\ and\ \citenamefont
  {Pi}}]{Barranco2006}%
  \BibitemOpen
  \bibfield  {author} {\bibinfo {author} {\bibfnamefont {M.}~\bibnamefont
  {Barranco}}, \bibinfo {author} {\bibfnamefont {R.}~\bibnamefont {Guardiola}},
  \bibinfo {author} {\bibfnamefont {S.}~\bibnamefont {Hern{\'{a}}ndez}},
  \bibinfo {author} {\bibfnamefont {R.}~\bibnamefont {Mayol}}, \bibinfo
  {author} {\bibfnamefont {J.}~\bibnamefont {Navarro}},\ and\ \bibinfo {author}
  {\bibfnamefont {M.}~\bibnamefont {Pi}},\ }\bibfield  {title} {\bibinfo
  {title} {Helium nanodroplets: an overview},\ }\href
  {https://doi.org/10.1007/s10909-006-9267-8} {\bibfield  {journal} {\bibinfo
  {journal} {J. Low Temp. Phys.}\ }\textbf {\bibinfo {volume} {142}},\ \bibinfo
  {pages} {1} (\bibinfo {year} {2006})}\BibitemShut {NoStop}%
\bibitem [{\citenamefont {Petrov}\ and\ \citenamefont
  {Shlyapnikov}(2001)}]{Petrov2001}%
  \BibitemOpen
  \bibfield  {author} {\bibinfo {author} {\bibfnamefont {D.~S.}\ \bibnamefont
  {Petrov}}\ and\ \bibinfo {author} {\bibfnamefont {G.~V.}\ \bibnamefont
  {Shlyapnikov}},\ }\bibfield  {title} {\bibinfo {title} {Interatomic
  collisions in a tightly confined {B}ose gas},\ }\href
  {https://doi.org/10.1103/PhysRevA.64.012706} {\bibfield  {journal} {\bibinfo
  {journal} {Phys. Rev. A}\ }\textbf {\bibinfo {volume} {64}},\ \bibinfo
  {pages} {012706} (\bibinfo {year} {2001})}\BibitemShut {NoStop}%
\bibitem [{\citenamefont {Mar{\'{\i}}n}\ \emph {et~al.}(2005)\citenamefont
  {Mar{\'{\i}}n}, \citenamefont {Boronat},\ and\ \citenamefont
  {Casulleras}}]{Marin05}%
  \BibitemOpen
  \bibfield  {author} {\bibinfo {author} {\bibfnamefont {J.~M.}\ \bibnamefont
  {Mar{\'{\i}}n}}, \bibinfo {author} {\bibfnamefont {J.}~\bibnamefont
  {Boronat}},\ and\ \bibinfo {author} {\bibfnamefont {J.}~\bibnamefont
  {Casulleras}},\ }\bibfield  {title} {\bibinfo {title} {Free surface of
  superfluid {$^{4}\mathrm{He}$} at zero temperature},\ }\href
  {https://doi.org/10.1103/PhysRevB.71.144518} {\bibfield  {journal} {\bibinfo
  {journal} {Phys. Rev. B}\ }\textbf {\bibinfo {volume} {71}},\ \bibinfo
  {pages} {144518} (\bibinfo {year} {2005})}\BibitemShut {NoStop}%
\end{thebibliography}
\end{document}